\documentclass[%
 aip,
 apl, 
 amsmath,amssymb,
 reprint, 
 nofootinbib 
]{revtex4-1}

\usepackage{graphicx}
\usepackage{dcolumn}
\usepackage{bm}

\usepackage[utf8]{inputenc}
\usepackage[T1]{fontenc}
\usepackage{mathptmx}
\usepackage{etoolbox}

\usepackage{amsmath,amssymb}

\usepackage{multirow}
\usepackage[colorlinks]{hyperref}
\usepackage{url}

\usepackage{xcolor}
\usepackage{comment}

\usepackage[mathlines]{lineno}

\usepackage{orcidlink}

\makeatletter
\def\@email#1#2{%
 \endgroup
 \patchcmd{\titleblock@produce}
  {\frontmatter@RRAPformat}
  {\frontmatter@RRAPformat{\produce@RRAP{*#1\href{mailto:#2}{#2}}}\frontmatter@RRAPformat}
  {}{}
}%
\makeatother

\newcounter{citecounter}

\newcommand\latin{\textit}

\begin{document}




\preprint{AIP/123-QED}

\title[A Low Radioactive Background Design Implementation Framework]{A Low Radioactive Background Design Implementation Framework} 
\author{J.~L. Orrell\textsuperscript{\orcidlink{0000-0001-7968-4051}}}
 \email{john.orrell@pnnl.gov}
\affiliation{
Pacific Northwest National Laboratory, Richland, WA 99352, USA
}

\date{\today}

\begin{abstract}
Low radioactive background instrumentation underpins modern rare-event physics searches for detection of particle-like dark matter and evidence of neutrinoless double beta decay of nuclei. In these searches, experimental sensitivity is increasingly limited by backgrounds rather than detector scale. \textit{Progress} over the last several decades has led to a mature set of techniques in background control spanning the disciplines of physics, chemistry, and engineering, though their application is often fragmented and highly experiment-specific. This work presents a process-oriented framework for low-background instrument design, emphasizing the translation of physics goals into quantitative constraints on design, fabrication, and construction. Current limitations and emerging challenges are discussed. The goal is to provide a practical and transferable methodology for designing low-background systems to reveal the \textit{Promise} of next-generation experiments in searches for particle-like dark matter and neutrinoless double beta decay.
\end{abstract}

\maketitle


Were it not for backgrounds, rare-event searches like dark matter detection \cite{Lewin1996,Undagoitia2015,Xia2026} and neutrinoless double beta decay \cite{Elliott2002,Vergados2012,DellOro2016,Dolinski2019} experiments could readily scale-up, taking advantage of sensitivity reach ($S$) scaling directly with detector mass ($m$) and exposure duration ($t$) (\textit{i.e.}, $S \sim m \cdot t$). The presence of backgrounds ($b$) enforces a law of diminishing returns (\textit{i.e.}, $S \sim \sqrt{m \cdot t / b}$) \cite{Heusser1995a,Avignone2005,Dodelson2009,Cremonesi2013,Schwingenheuer2013,GomezCadenas2023}. These experiments, which are fundamentally ionizing radiation detection counting experiments \cite{Heusser1995a,Knoll2010}, have reached a regime in which radioactive background reduction is a major consideration within the detailed experimental design, planning, and construction (\textit{e.g.}, \cite{Akerib2020_LZ_AssayCleanliness,Aprile2017_Materials,Abgrall2016_MajoranaAssay}). While individual techniques---simulation \cite{Agostinelli2003,Allison2006,Amako2005,Battistoni2015,Bohlen2014,Ahdida2022}, shielding \cite{Heusser1995a,Laubenstein2004,Mei2006,Chepel2013}, material screening \cite{Heusser2006}, and radon mitigation \cite{Heusser1992,Clemenza2011,Street2018}---are well developed\footnote{In a field with a long history, citations are intended as \latin{exempli gratia}.}, their integration into a coherent design methodology remains\ldots uneven.

Nearly 40 years have passed since the first published limits on (particle-like) cold dark matter \cite{Ahlen1987}. The intervening decades have shown tremendous \textit{Progress} in the methods necessary for low radioactive background instruments to perform these searches. The \textit{Promise} lies in the maturity of the field to successfully execute experimental instrumentation development spanning a decade or more. A key transition---the focus of this work---is a framework that enables teams of physicists, chemists, and engineers to successfully collaborate over these decade-long efforts. This article outlines that framework in the hope of enhancing the \textit{Progress \& Promise}\footnote{This work was prepared for the Special Topic, \textit{Progress \& Promise in the Hunt for Dark Matter}.} of future large-scale rare-event searches for particle-like dark matter and neutrinoless double beta decay.


\begin{figure*}
    \centering
    \includegraphics[width=1.00\linewidth]{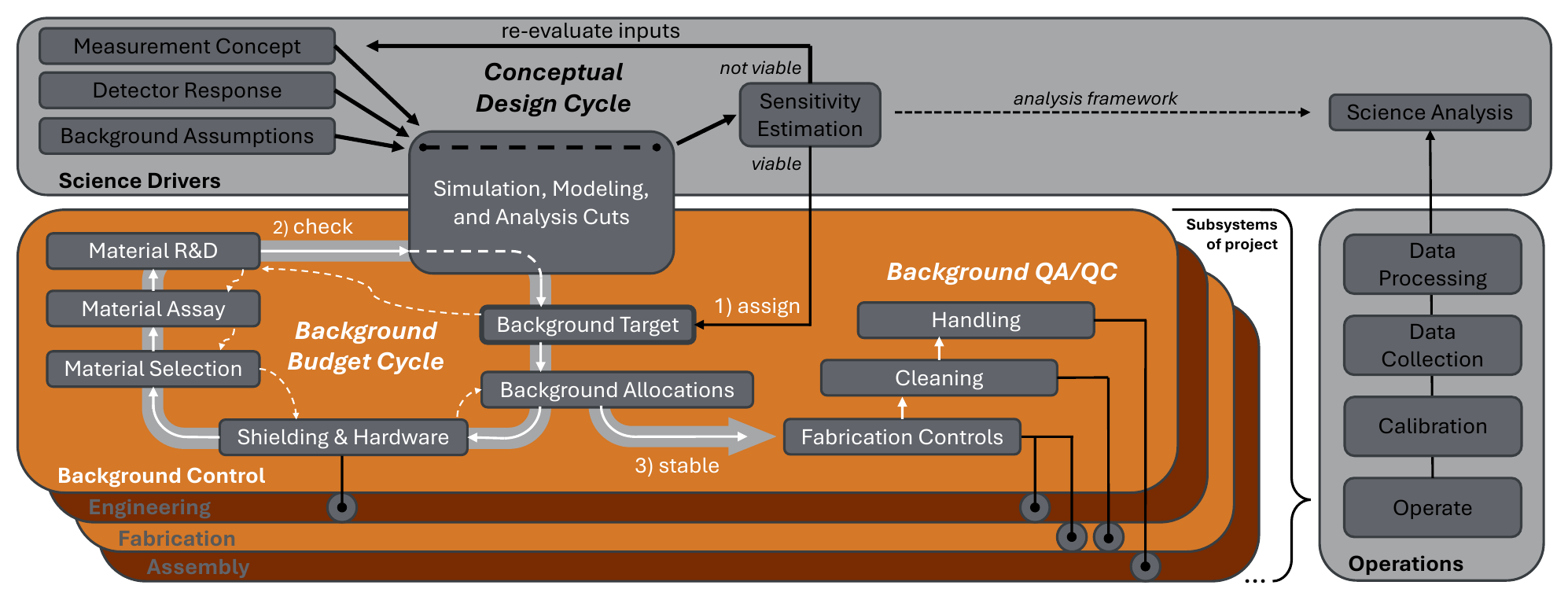}
    \caption{Background control processes within the context of experimental planning and execution.}
    \label{fig:framework}
\end{figure*}

A \textbf{\emph{background control framework}} is diagrammatically represented in Figure~\ref{fig:framework}, and is intentionally highlighted as one aspect of rare-event experiment development. This background control framework is primarily focused on mitigating backgrounds induced by or associated with sources of ionizing radiation. More generally, a background in a rare-event search is \emph{any} recorded event that mimics the sought-after signal. Such backgrounds may also include systematic backgrounds associated with detector design or response features. In the case of rare-event searches such as particle dark matter detection and neutrinoless double beta decay, the sought-after signal is typically an energy deposition within a detector material in the range from tens of eV to several MeV. This work presents a framework for assessing and controlling background events due to ubiquitous, naturally occurring radiation sources. A key conceptual idea used within this framework is a background model that itemizes and estimates all anticipated contributions to the rate of background events that will obscure a signal and limit the sensitivity of the rare-event search. The following presentation of a radioactive background control framework will use Figure~\ref{fig:framework} as a guide.


\emph{Conceptual development} is shown within the ``science drivers'' (upper) portion of the Figure~\ref{fig:framework} diagram. The conceptual design cycle consists of basic input assumptions of a measurement concept \cite{Undagoitia2015,Schumann2019,Krauss2025}, a detector response function \cite{Kleinknecht1987,Nikl2006,Milbrath2008,Knoll2010}, and background assumptions \cite{Heusser1995a,Formaggio2004}. Initially, simple simulation and modeling are used to estimate if the founding assumptions can lead to an experiment that meets the sensitivity needed for a target physics goal.

Background evaluation often begins with a zero-background assumption to determine the required experimental scale (\textit{i.e.}, the sensitive detector's mass and exposure duration). In later passes during conceptual development, the background assumptions will include the anticipated dominant background(s), or more simply, a total expected rate in a region of interest\footnote{A region of interest may be within one variable (\textit{e.g.}, energy) or multiple variables including position within the detector or other characteristic event parameters.}, typically based on the rates achieved in similar, preceding instruments. These approaches are reasonable as a more detailed background budget is best expressed in operational units, tied explicitly to refined assumptions on detector response and data analysis approaches. That is, the background rate metric (or background index) \cite{Schumann2019,Dolinski2019,Dodelson2009} for a given experiment is best aligned with a unit measurable during operation and is conducive to anticipated science analysis. An example background rate metric is the number of counts per kilogram of detector mass, per kiloelectron-volt of energy in the region of interest, per year of exposure (\textit{i.e.}, counts/kg/keV/year).

When a viable experimental concept is determined, further design refinement is driven by a choice of a target total allowable background rate. The exact allowable background rate assignment depends on a risk analysis\footnote{Questions are: How well are the background sources known? What is the likelihood new background sources will need consideration? How likely are estimates of the background rates to grow once engineering design requirements are introduced?}. This informed choice of a target total background rate will drive decisions within the background budget cycle (see Figure~\ref{fig:framework}). This is the first of two informed choices. To repeat, a maximum allowable target background rate within a defined region of interest is assigned (chosen) and then used to subsequently define requirements for detailed engineering, fabrication, and assembly.


\emph{Background allocations} occur in the background budget cycle (see Figure~\ref{fig:framework}). The target total background rate is partitioned into allocations across all potential sources that could contribute to the total background rate. These allocations are again made through informed choice. However, this second informed choice is continually reviewed, and intermittently revised, as experimental design and knowledge of background sources are improved. In contrast, the target total background must remain fixed to ensure the final instrument remains scientifically viable.

\begin{figure}
    \centering
    \includegraphics[width=1.00\linewidth]{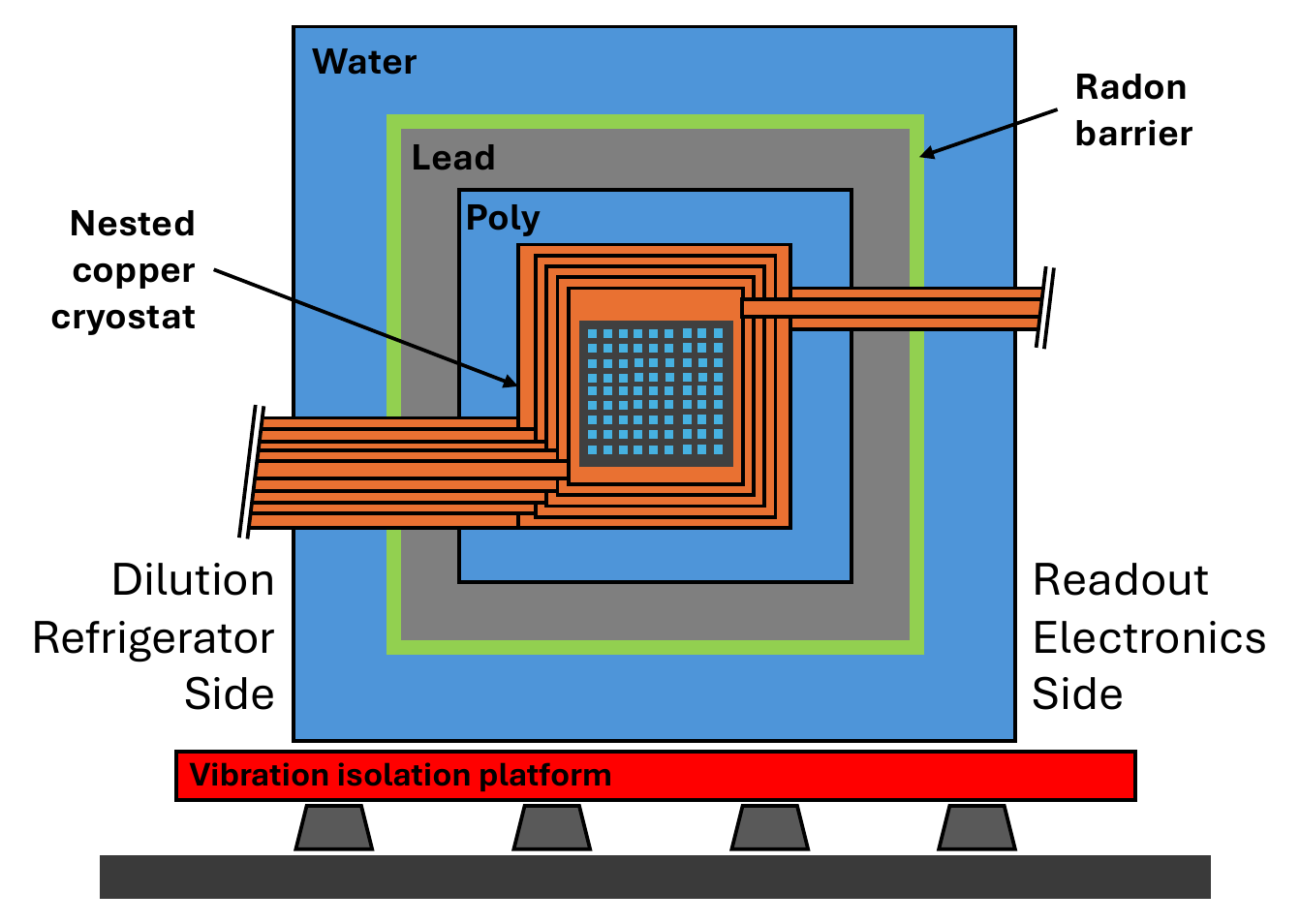}
    \caption{Concept for a nested shield around an array of quasiparticle detectors \cite{Hochberg2016}, shown as small squares. An inner-most tungsten (W) container houses the detector array and is located within five cryostat cans, composed of electroformed copper (eCu). In addition to the polyethylene (poly), lead, and water that provide passive shielding, a radon barrier is located between the water and lead. This figure supports presentation of background types and sources in Table~\ref{tab:budget}.}
    \label{fig:qpd-concept}
\end{figure}

Table~\ref{tab:budget} is set-up as a taxonomy of background types and sources that most dark matter and neutrinoless double beta decay experiments will need to consider. To provide some increased specificity, Table~\ref{tab:budget} elaborates the taxonomy for a background budget of the quasiparticle detector concept described in Hochberg \textit{et al.} \cite{Hochberg2016}\footnote{Unfortunately, space in this report does not permit an extended development of this example. The author had intended to explore throughout this work specific design choices related this quasiparticle detector concept.}. To enhance the understanding of Table~\ref{tab:budget}, Figure~\ref{fig:qpd-concept} provides a conceptual diagram of a shield for the quasiparticle detector concept, patterned after the nested shield design used for SuperCDMS SNOLAB \cite{Agnese2017}.

The quasiparticle detector concept described in Hochberg \textit{et al.} is appropriate for consideration as it aims for direct detection of particle dark matter with masses down to the keV scale. The concept would seek dark matter detection through coupling to the electrons in a superconductor. Such electrons are plentiful in fully superconducting aluminum absorbers. Interactions with dark matter could excite the electrons across the meV-scale superconducting gap, creating quasiparticles detectable with transition edge sensors. The Hochberg \textit{et al.} quasiparticle detector concept proposes setting interaction cross section limits after approximately 4~years of exposure of a detector array consisting of 750 aluminum absorbers with dimensions $5 \times 5 \times 5$~mm$^3$.

As a general approach, for each background source identified for a specific experiment design, the allocated background rate is translated into a design guideline by iterating through the background budget cycle shown in Figure~\ref{fig:framework}. This iterative assessment approach will lead to prescribed shielding design, material selection requirements, fabrication guidelines, handling plans, and construction controls so that the instrument meets the target background rate. That is, shielding must meet the necessary thickness to achieve desired suppression factors \cite{Heusser1995a,Formaggio2004}, materials must meet specified levels of radio-purity \cite{Leonard2008,Aprile2017_Materials}, handling of materials must meet targets for exposure to cosmic ray secondaries \cite{Cebrian2017,Baudis2015} and radon \cite{Heusser1992,Clemenza2011,Street2018} through imposed schedules of activity \cite{Abgrall2016_MajoranaAssay}. These details underpin the background model and connect a target background rate from each contributor into a concrete guideline for specific material selection and exposure control requirements.

Despite the background budget allocation planning, there are two typical failures of process. The first failure of process is treating the background budget as descriptive rather than prescriptive. Used correctly, a background budget forces ``hard'' choices regarding which background sources receive (mitigation) attention. On the flip-side, it is important to cease pursuing improvements when a background source is no longer a dominant contributor. The second failure of process is not providing any margin in the total allowed background rate. For example, if an experiment requires a total background rate of $2.2$~counts/kg/keV/year in the region of interest, then the allocated background contributions might total to no more than, say, $2.0$~counts/kg/keV/year, allowing a $10$\% margin of increase in background rates from all contributing sources. The $10$\% margin just mentioned is the first informed choice noted above. If it is expected to be difficult to control backgrounds, a factor of $2$ (\textit{i.e.}, $100$\% margin) might be appropriate\footnote{A $100$\% margin may sound absurdly large. However, if one of several (\textit{i.e.}, $\sim$~5) dominant contributing background sources exceeds target by $10\times$, this $100$\% margin may yet accommodate that unplanned deviation.}. If the background allocations are set such that they fully saturate the allowed total background rate, it is highly likely the experiment will fail to meet its sensitivity goals. Based on the author's experience, the final achieved background rate is often higher than initially planned; there's usually a surprise in store when pushing for unprecedented low background levels. What follows in this article are suggested guidelines to reduced the number and severity of surprises.

\begin{table}
\caption{\label{tab:budget}Hypothetical background list which is relevant to a quasiparticle detector concept \cite{Hochberg2016}, as well as being intended as a template for most large, low radioactive background instruments. See Figure~\ref{fig:qpd-concept}.}
\renewcommand{\arraystretch}{1.1}
\begin{tabular}{lc}
\textbf{Background Source} & \textbf{References} \\
\hline \hline
\underline{Irreducible}\footnote{These backgrounds are set by Nature and can't be reduced by shielding or process control, though clever crafting of detector response may reduce their impact.} & \\
\ \ Solar neutrinos & \cite{Strigari2009,Billard2014,OHare2021} \\
\ \ Atmospheric neutrinos & \cite{Strigari2009,Billard2014,OHare2021} \\
\hline
\underline{Detector Internal Contamination}  & \\
\ \ $^{238}$U-chain, $^{232}$Th-chain, $^{40}$K & \cite{Leonard2008,Aznar2013} \\
\ \ $^{26}$Al & \cite{Reyss1976,Heusser1995a,Zhou2026} \\
\hline
\underline{Detector Internal Activation}  & \\
\ \ Tritium ($^{3}$H) & \cite{Agnese2019,Saldanha2020} \\
\ \ Activation (\textit{in situ})\footnote{From muons and muon-induced products. For example, muon-induced neutrons capturing on $^{136}$Xe resulting in radioactive $^{137}$Xe \cite{Rogers2020}.} & \cite{Heusser1995a,Empl2014,Zhou2026} \\
\hline
\underline{Non-detector Material Internal Contamination} & \\
\ \ W (interior shield)~& \cite{DiVacri2026} \\
\ \ Cables~& \cite{Haufe2020,Aprile2017_Materials,Arnquist2020} \\
\ \ Refrigeration-related hardware & \cite{Loer2024} \\
\ \ Electroform Cu (cryostat) & \cite{Abgrall2016_MajoranaAssay} \\
\ \ Interior polyethylene & \cite{Arnquist2016} \\
\ \ Lead shield ($^{210}$Pb) & \cite{Orrell2016,Keillor2017,Vojtyla1996} \\
\ \ Ultra pure water shield\footnote{The lead shield should eliminate any background from the water shield.} & \cite{Albanese2021} \\
\hline
\underline{Non-detector Material Internal Activation} & \\
\ \ W (\textit{e.g.}, $^{181}$W, $^{179}$Ta) & \cite{Cebrian2017,Back2008,Koning2019TENDL} \\
\ \ Electroform Cu\footnote{Assume electroforming and fabrication can occur in an underground lab, thereby mitigating against cosmogenic activation that produces $^{60}$Co and other radioactive isotopes in copper.} & \cite{Aalseth2012,Hoppe2014,Abgrall2025_MJD} \\
\hline
\underline{Surface Contamination\footnote{Surface contamination on non-detector materials is routine to address. Surface contamination on detectors is often particularly challenging due to unique detector response, and is thus often treated separately.}} & \\
\ \ Radon progeny ($^{210}$Pb) & \cite{Heusser1992,Wojcik2017,Zuzel2009} \\
\ \ Dust ($^{238}$U-chain, $^{232}$Th-chain, $^{40}$K) & \cite{Aprile2017_Materials,Akerib2020_LZ_AssayCleanliness,Abgrall2016_MajoranaAssay} \\
\ \ Calibration tube contamination\footnote{Specific to the calibration source(s) used.} & -- \\
\hline
\underline{Cavern} & \\
\ \ Gamma-rays ($^{238}$U, $^{232}$Th, $^{40}$K) & \cite{Heusser1995a} \\
\ \ Spontaneous fission neutrons & \cite{Mei2006} \\
\ \ Muon-induced neutrons & \cite{Mei2006} \\
\hline
\underline{Unknown origin background} & \\
\ \ Low energy excess (LEE)\footnote{Further description and discussion of LEE is provided later in this work.} & \cite{EXCESS2022,Baxter2025} \\
\hline \hline
\end{tabular}
\end{table}

\emph{Shielding} is a key initial consideration to mitigate against background sources from the natural environment. Low radioactive background instruments are shielded from cosmic rays by being underground. Deeper is better \cite{Mei2006,Formaggio2004} but there is limited space in deep underground labs and access is often limited. Shallow underground labs \cite{Aalseth2012,Loosli1986} are useful for assay measurement systems, instrument development, and storage/fabrication of materials sensitive to activation by cosmic ray secondaries \cite{Poudel2026}. Characteristics of various deep underground research laboratories located around the world are available in the literature \cite{Bettini2012,Ianni2021,Baudis2022}.

More immediately surrounding the instrument, low radioactive background shielding systems \cite{Heusser1995a,Formaggio2004} are designed to attenuate gamma-ray and neutron backgrounds, typically through layered structures \cite{Heusser1995a,Angloher2022}. However, shielding introduces competing effects, including material-borne backgrounds from the shielding materials themselves and design constraints associated with trying to create ``hermetic'' (fully enclosing) shields. At deep underground depths, it is often possible to make shields thick enough to set external background sources far below other background sources\footnote{Notably, at shallow underground locations shields can readily become a source of muon and fast neutron induced backgrounds \cite{Mei2006}.}. One particularly effective strategy in single volume, ``monolithic'' detectors is to use event position reconstruction to create a ``fiducial'' volume for analysis that is contiguous with an active, exterior ``non-fiducial'' veto-detector volume \cite{Schumann2019,Aprile2014,Akerib2018_LUX_PosRecon,Aprile2017_XENON1T_Design}. This is also referred to as ``self-shielding'' and is highly effective so long as it is not space and cost prohibitive. Despite the availability of deep underground laboratories and the maturity of shielding concepts, \textit{in situ} activation resulting from muons and muon-induced neutrons are a background to consider carefully.

Similar to self-shielding and fiducialization, separate readout systems can specifically provide active veto signals against problematic background-inducing processes, especially muons and neutrons generated by muons \cite{Akimov2010,Bellini2011,Schmidt2013,Agostini2018_GERDA_LArVeto}. These active veto shields are often composed of scintillating plastic or liquid, sometimes loaded with Gd to increase neutron sensitivity \cite{Haselschwardt2019}. Additionally, there is a wide range of event-rejection methods based on detector response, which are beyond the scope of this work. Shielding and detector response are the two main conceptual design handles employed prior to beginning the process of background reduction through material selection, handling controls, and construction planning.


\emph{Material assay} methods are numerous, including neutron activation analysis \cite{Abdelnour2025} (for specific isotopes) and alpha spectroscopy \cite{Vajda2020} (especially useful for $^{210}$Pb/$^{210}$Po analysis), though in practice inductively coupled plasma mass spectrometry (ICP-MS) and high purity germanium (HPGe) gamma-ray spectroscopy are the primary methods used for material selection. ICP-MS is advantageous for high-sensitivity, rapid screening for the long-lived primordial isotopes at the top of the U- and Th-decay chains. HPGe is advantageous for isotopes with higher specific activities and energetic gamma- and x-ray emissions. 

As stated, ICP-MS is extremely sensitive \cite{LaFerriere2015}. However, as the method determines the concentration of radio-impurities through counting long-lived isotopes, an assumption is often required that the subsequent decay chain of isotopes is in secular equilibrium with the long-lived parent. Material processing and purification can readily create disequilibrium in radioactive decay chains. The assumption of secular equilibrium is thus a gap in ICP-MS material assay results evaluation. The obvious option is to switch to a radiometric measurement, such as HPGe gamma-ray assay \cite{Laubenstein2004,Heusser2006}, to remove the assumption of secular equilibrium. However, HPGe instruments often lack the required sensitivity. Thus, an effective material selection program uses multiple assay techniques to bolster confidence that (1) required sensitivity is met and (2) any assumptions of decay chain equilibrium are not hiding an important gap in knowledge of key background sources.

Importantly, assay to support material selection must account for batch-to-batch variation \cite{Aprile2017_Materials,Akerib2020_LZ_AssayCleanliness}. At minimum, a material selection program should include an assay to validate the material selection and procurement, followed by an ``as built'' assay measurement to determine the radio-impurity concentration of the final materials used in the instrument construction. An idealized program would include evaluation of the batch-to-batch variation of radio-impurities within each selected material type. This provides two valuable outcomes. First, knowledge of batch-to-batch variation provides a quantitative prediction for the final product's variation. Second, it is often impossible to perform 100\% assay of all final materials, so a program of batch-to-batch radio-impurity variation assessment provides a quantitative prediction of the systematic uncertainty associated with background rate estimates in the final ``as built'' instrument.

Today, experimental designs often require material purity R\&D efforts. The goal is to find or develop a process that produces a material of suitable radio-purity to meet a material's target background allocation. Some examples of material R\&D include electroformed copper \cite{Hoppe2014}, CVD Ni \cite{Roosendaal2026} and W \cite{DiVacri2026}, ultra-pure LAB \cite{Anderson2021}, NaI \cite{Suerfu2020}, and production of underground-sourced Ar \cite{Agnes2024}. Material R\&D is time consuming as it often relies upon reassessing foundational chemistry and materials production techniques, demanding close iteration with suppliers. Nevertheless, developing an ultra-pure material for a next generation rare-event search is extremely fulfilling, high impact, and a long-term advancement for the broader community of researchers.


\emph{Simulations and modeling} of radiation transport\footnote{For modeling radiation transport within particle dark matter and neutrinoless double beta decay experiments, typical ``general purpose'' simulation packages include Geant4 \cite{Agostinelli2003,Allison2006,Allison2016}, Fluka \cite{Bohlen2014,Battistoni2015,Ahdida2022}, and MCNP \cite{Sweezy2003,Shultis2024,Kulesza2026}, used either directly or as core components of a design-specific code base.} provide predictive capability and are a critical, unifying tool throughout the conceptualization, design, and science analysis phases of an experiment. To represent this in Figure~\ref{fig:framework} the simulation and modeling box spans the upper and lower portions of the diagram. This also means the goals of simulation and modeling evolve, changing the functional status of the tool. During conceptualization, modeling and simulation provide methodological rationale for pursuing a science objective. During instrument design, modeling and simulation are expanded in detail to assess conceivable background sources and serve as a quantitative calculator for placing constraints on design. During the science analysis phase the model and simulation are often simplified to provide a manageable, but quantitative prediction of likely background rates and features that will dominate the background in an operating experiment. These different functions almost inevitably create friction as the development needs change, sometimes resulting in entirely different code bases being used over the course of the experiment.

As part of the background budget cycle of development, simulation and modeling provides continuously updated assessment of how potential backgrounds may impact the total background rate. When the background budget cycle is active the background model and background allocations evolve significantly, gathering qualitative confidence and quantitative refinement. As the background model matures and solidifies, material selection will evolve from a search-oriented activity toward a focus on procurement and fabrication.

In the author's experience, simulation geometry fidelity is easily made overly detailed (\textit{e.g.}, adding dozens of flange bolts to a cryostat). On the other hand, instrument complexity often necessitates making obfuscating simplifications (\textit{e.g.}, treating a complicated 10-material device as a single element within the simulation geometry). A systematic challenge is the inherent range of application of the simulation code base and, in some cases, the need for extrapolation to energy ranges outside of a simulation code's validated performance. For example, very low energy depositions and ensuing particle transport may require specialized packages or additional codes\footnote{As examples of specialized code packages for low energy depositions, there are the Geant4 low energy \cite{Apostolakis1999} and PENELOPE \cite{Salvat2001} packages as well as standalone codes such as Stopping and Range of Ions in Matter (SRIM) \cite{Ziegler2010}.}. Regardless of the challenges faced, the primary goal is to ensure a level of simulation fidelity that allows decision making with respect to engineering design and material selection \cite{Boswell2011}. That is, each material assay result should contribute to the background assessment through either direct material-to-component relationships or through mass-weighted effective contributions within a simulation geometry element \cite{Loer2019}. When material assay results are upper limits rather than measured values, it is best to treat the upper limit as a conservative (upper) value \cite{Tsang2018}. However, this has significant drawbacks (\textit{i.e.}, creating large uncertainty) if these materials are significant contributors to the overall background rate.


\emph{Fabrication controls, cleaning, and handling} become a focus, as shown in Figure~\ref{fig:framework}, when the development of the background budget cycle stabilizes into a set of agreed upon background allocations. This transition is made to ensure fabrication controls, cleaning, and handling procedures will support attainment of the target background level. These approaches drive practical decisions in engineering, fabrication, and assembly.

Engineering design is strongly restricted by a limited palette of materials available for construction. In particular, finding radioactively pure structural materials is often difficult. For example, copper \cite{Hoppe2014,Abgrall2016_MajoranaAssay} and titanium \cite{Akerib2020_LZ_AssayCleanliness,Aprile2017_Materials} often appear in low radioactive background designs for this reason. Even with an appropriate material choice, selecting a vendor able to supply reproducible, qualified low radioactivity material is a necessary, early-in-the-planning effort for nearly all experiment construction efforts.

Fabrication processes must ensure production does not spoil the radio-purity of the selected materials. Care is taken to ensure radioactivity-bearing tooling is not embedded into parts. Pre- and post-production cleaning regimes are used to remove any potential trace radioactive contamination from surfaces \cite{Abgrall2016_MajoranaAssay,Christofferson2018,Akerib2020_LZ_AssayCleanliness}. Exposure-based background sources of concern during these stages include dust particulate and radon progeny accumulation on the surfaces of components \cite{Wojcik2017,Zuzel2009,Aprile2017_Materials}. Additionally, the decay of radon progeny on materials can result in recoil-driven surface-embedding (\textit{i.e.}, implantation) of radioactive nuclei, especially $^{210}$Pb, which can pose a long-lived, difficult to remove source of background events \cite{Clemenza2011}. For all these reasons fabrication often occurs within, or leads immediately into, controlled environments such as clean rooms, radon controlled environments, and exposure control packaging and storage. In these ways, once fabricated, handling of components is a thoroughly planned process ensuring assembly keeps within assigned background allocations.


\textbf{\emph{Future directions}} in low radioactive background methods and design will benefit dark matter and neutrinoless double beta decay experiments as they increase in size and complexity. More sensitive assay techniques and access to materials lower in trace radioactive contamination are necessary, of course. However, rather than pushing on these points, this work will identify other open challenges, identify opportunities, and suggest methodological improvements.


\emph{Open challenges and opportunities} present themselves for specific background sources. The five considered here are, by the author's evaluation, the most pertinent today.

(1) Disequilibrium in radioactive decay chains is a challenge to confidence in the final background level of an instrument. The root of the challenge is due the limited suite of material assay tools which do not (currently) provide equivalent levels of sensitivity throughout the decay chain series. One appealing solution is to develop ``complementary assays'' for materials where two or more assay methods are routinely used to reveal the presence of disequilibrium. For example, a routine combination of high sensitivity HPGe, ICP-MS, and chemical separation permitting alpha spectroscopy. This triple assay approach would provide an initial assessment for full-chain gamma-ray emission, quantification of the top of the progenitor chain, and a middle-decay-chain measurement, respectively. 

(2) Radon is a special case of decay chain disequilibrium because it is a nonreactive, mobile noble gas \cite{Heusser1992,Wojcik2017,Schnee2023}. Through diffusive processes radon can move from within a solid material into nearby liquid or gas volumes, allowing for further transport within a laboratory or instrument \cite{Street2018,Miller2018}. These challenges to radon mitigation call for methodological developments. First, assay techniques that measure precursors and progeny of radon will assist in quantifying the radioactive decay chain concentrations in materials, providing a cross check on radon emanation measurements \cite{Zuzel2009}. Additionally, the radon emanation process is amenable to detailed microscopic study, with focuses on diffusion processes and the effect of material interfaces \cite{Wu2025}. Finally, mitigation methods including (likely, thermally-driven) material processing may reduce the concentration of radon precursors, while barrier materials (\textit{e.g.}, electro-plating \cite{Balogh2021,Jorg2026} or nylon \cite{Benziger2007}) may impede the movement of radon.

(3) Material purification R\&D was mentioned above, which focused on the bulk purity of detector and structural materials. The future of materials R\&D will likely include complex, multiple material instrumentation (\textit{e.g.}, cables \cite{Haufe2020,Aprile2017_Materials,Arnquist2020}) which are evaluated through their entire fabrication process to identify and mitigate the steps where background sources are entrained. Once the problematic processing or production steps are identified, the culprit material or reagents are replaced or purified to reduce the amount of background source added. Electronics and photon sensors are the likely focus for the next generation of material radio-purity development.

(4) Cosmogenic activation occurs when cosmic-ray secondaries produce long-lived radioisotopes in detector or shielding materials during fabrication, shipping, or storage above ground. As most materials purchased commercially have entirely unknown cosmic ray secondary exposure histories, it is difficult to estimate and ensure cosmogenic activation is sufficiently low. Furthermore, direct assay is frequently insensitive at the levels needed for experiments \cite{Cebrian2017,Baudis2015,Cebrian2010}. Activation estimates rely on exposure tracking, production cross sections, and modeling codes (\textit{e.g.}, COSMO \cite{Martoff1992}, ACTIVIA \cite{Back2008}). The estimates carry order-unity uncertainties \cite{Martoff1992,Back2008,Cebrian2017} so empirical estimates based on observations are often used as a reference. One recent example \cite{Agnese2019} identified tritium ($^3$H) produced by nuclear spallation as well as a range of unstable nuclei\footnote{Long-lived nuclei with masses lower than germanium were identified \cite{Agnese2019}: $^{49}$V, $^{54}$Mn, $^{55}$Fe, $^{56,57,58}$Co, $^{65}$Zn, $^{68}$Ga, $^{68,71}$Ge.} present in a germanium-based particle dark matter detector due to cosmogenic activation. To address this predictive gap, controlled irradiation using neutron beams with energy spectra that approximate those of cosmic-ray secondary neutrons can benchmark isotope production rates in key materials needed for future rare-event experiments \cite{Gordon2004,Wender1993,Saldanha2020,Saldanha2023,Saldanha2025}.

(5) Table~\ref{tab:budget} lists low energy excess (LEE) as a background of unknown origin. Within the last decade, the community has recognized a background event rate occurring in solid-state particle dark matter detectors that appears as an excess at sub-keV energy scales \cite{EXCESS2022,Baxter2025}. The cause of LEE events is unknown, though hypotheses include stress relaxations in detector mounts, thin films composing sensors on the absorber, or neutron-induced defects within the absorber bulk \cite{Heikinheimo2022,Mondal2026}. Multiple efforts have noted that the LEE event rate decreases during cryogenic operation, but is elevated (``reset'') each time the devices are warmed to room temperature \cite{Chang2025,Mondal2026}. If the underlying cause is material stress \cite{Romani2024}, the mitigation methods likely include attention to fabrication (\textit{e.g.}, thin-film stress reduction), post-fabrication processing (\textit{e.g.}, annealing), and management of environmental history (\textit{e.g.}, thermal cycling) \cite{Abele2026,Zema2026}. If radiation, such as neutrons produced by cosmic-ray secondaries, is a contributor \cite{Armatol2026}, then the same methods for limiting cosmic ray secondary induced activation described above are a likely mitigation approach. At present, the unknown origin of LEE events makes background rate estimation difficult within the design framework described in this work. Thus, for now, relying on prior observations and phased deployment to assess and characterize backgrounds from LEE is advisable.


\emph{Material tracking} \cite{Abgrall2016_MajoranaAssay,Akerib2020_LZ_AssayCleanliness} is critical for quantifying and mitigating exposure-based background sources including both cosmogenic activation \cite{Cebrian2017,Cebrian2010,Baudis2015} as well as radon and particulate (\textit{i.e.}, dust) exposure \cite{Wojcik2017,Cebrian2017,Aprile2017_Materials}. Detailed material tracking can suffer from inconsistent human execution. Modern, industry-driven inventory tracking software and hardware can provide a ready solution. Implementing these material tracking methods requires upfront investment and an early commitment to planning. It is recommended to implement a method whereby all material components---including assay samples, items intended for construction, and any spare parts---are assigned a serial number and/or bar code (or QR code). The key information to record is each location and time of arrival/departure as well as whenever a fabrication step takes place \cite{Abgrall2016_MajoranaAssay,Akerib2020_LZ_AssayCleanliness}. The goal is to create a comprehensive, computer-readable database of all processing and handling steps, for all assay samples and all material components.


\emph{Methodology standardization} will continue to provide value. Gone are the days when building a low radioactive background instrument hinged on knowing someone with access to ancient low-activity lead \cite{Alessandrello1998,Orrell2016,Keillor2017}, a singular high sensitivity HPGe counter for material assay \cite{Heusser2006,Laubenstein2004,Baudis2011}, or knowledge of a proprietary recipe for preparation of a key detector material \cite{Hoppe2014,Benziger2007,Aprile2017_Materials}. The community now routinely publishes the methodological developments \cite{Abgrall2016_MajoranaAssay,Akerib2020_LZ_AssayCleanliness,Aprile2017_Materials} and the latest assessments of available high purity materials \cite{Aprile2017_Materials,Akerib2020_LZ_AssayCleanliness,Abgrall2016_MajoranaAssay}. These standardizations of technique and terminology are a further enhancement for the field. At present, large scale low radioactive background instruments for dark matter and neutrinoless double beta decay are built on decade-long time scales. This requires a means for communication and continuity across multiple years and now, often, decades of planning and development. 


In conclusion, low radioactive background instrument design and construction is achieved through the consistent and comprehensive use of the full suite of methods and techniques available. The framework presented here is intended to provide a means to translate physics goals into design requirements and engineering guidelines, that together will enable systematic control of background sources. As experiments push toward increasingly lower radioactive background levels, disciplined design methods will become as critical as advances in detector technology. Such programs are one aspect of Progress \& Promise in future rare-event searches such as detection of particle dark matter and neutrinoless double beta decay.


The author acknowledges the low radioactive background community for the development of the techniques and practices summarized here. The author's summary in this work is an attempt to collect the ideas of many into a coherent framework. The author hopes the framework is well received by the community. This work was partially supported by the U.S. Department of Energy's Office High Energy and Nuclear Physics under contract DE-AC05-76RL01830 at Pacific Northwest National Laboratory which is operated by the Battelle Memorial Institute.


\bibliography{aipsamp}

\end{document}